\documentclass{llncs}

\usepackage[T1]{fontenc}
\usepackage{newtxtext}
\usepackage[varvw]{newtxmath}
\usepackage{graphicx}
\usepackage{booktabs}
\usepackage{microtype}
\usepackage[hidelinks]{hyperref}
\hypersetup{
  pdftitle={1STAR: Narrative Story Structuring for Operator-Centric Interactive Video Event Retrieval System},
  pdfauthor={Dinh-Nguyen Tu, Minh-Trung Le, Truong-Kha Khuu, Dinh-Nguyen Nguyen, Phuc-Thai Tran, Cong-Diem-Hang Nguyen, Hai-Dang Nguyen},
  pdfkeywords={Interactive Video Event Retrieval, Operator-Centric Design, Vision-Language Models, Narrative Video Structuring, Known-Item Search}}
\usepackage{cite}
\usepackage{tikz}
\usetikzlibrary{shapes.geometric,arrows.meta,positioning,calc,fit}
\begin{document}

\title{1STAR: Narrative Story Structuring for Operator-Centric Interactive Video Event Retrieval System}
\titlerunning{1STAR: Story Structuring for Operator-Centric Video Event Retrieval}

\author{
    Dinh-Nguyen Tu\inst{1}\thanks{Corresponding author: \email{tudinhbon2009@gmail.com}}\orcidID{0009-0009-7489-1102} \and
    Minh-Trung Le\inst{1}\orcidID{0009-0008-9747-9244} \and
    Truong-Kha Khuu\inst{1}\orcidID{0009-0006-0999-1770} \and
    Dinh-Nguyen Nguyen\inst{1}\orcidID{0009-0008-5548-5144} \and
    Phuc-Thai Tran\inst{1}\orcidID{0009-0005-0844-5893} \and
    Cong-Diem-Hang Nguyen\inst{1}\orcidID{0009-0007-1796-5043} \and
    Hai-Dang Nguyen\inst{2,1}\orcidID{0000-0003-0888-8908}
}
\authorrunning{D.-N. Tu et al.}

\institute{
    High School for the Gifted, Vietnam National University Ho Chi Minh City, Ho Chi Minh City, Vietnam\\
    \email{\{tudinhbon2009, minhtrung11012009, khuutruongkha, nguyennguyendinh246, tranphucthai2009, ncdh.moony\}@gmail.com} \and
    Software Engineering Laboratory, Faculty of Information Technology,\\
    University of Science, Vietnam National University Ho Chi Minh City, Ho Chi Minh City, Vietnam\\
    \email{nhdang@selab.hcmus.edu.vn}
}

\maketitle
\begin{tikzpicture}[remember picture,overlay]
\node[anchor=north,yshift=-0.9cm,font=\footnotesize\itshape,text=black!75] at (current page.north) {Accepted for publication in SOICT 2026 (Springer CCIS).};
\end{tikzpicture}

\begin{abstract}
Interactive video event retrieval under time pressure burdens the operator as well as the engine: queries must be trimmed to fit the encoder, modalities switched on and off, and non-target segments remembered. We present \textbf{1STAR}, automating these frictions by default while preserving operator control, in two ways. First, a narrative \textbf{Story} modality: Gemini 3.8 Flash structures Optical Character Recognition (OCR) and Automatic Speech Recognition (ASR) into Intro, Main, Bumper and Outro units, replacing noisy separate text lanes. Added to the visual index (WeMM-Embedding-2B), raw OCR and ASR lanes dilute ranking and lower R@50 from 86.5\% to 79.0\%; the synthesized Story lane raises it to 94.0\%. The same units drive story-level deduplication and submission guardrails; on 100~hand-marked bumpers, start and end errors sum to at most 3\,s (88 within 1\,s). Second, this long-context embedding index accepts untrimmed hints in place of a rank fusion of three dual-encoders. On 200~team-written known-item queries (English translations) over 1.23M~keyframes, untrimmed hints give Mean Reciprocal Rank (MRR) of 0.45 (R@50 86.5\%), 2.4~times the 0.19 (58.0\%) of the fusion fed a query an operator compressed by hand to fit its text towers. Truncating WeMM's input at 77~tokens removes the gain from added hints. In the AI Challenge Ho Chi Minh City 2026 (AIC HCMC 2026) finals~\cite{AIChallenge2026}, 1STAR received an \textbf{Excellent} overall performance rating from the organizers, securing \textbf{Outstanding} in Visual Known-Item Search (VKIS) alongside \textbf{Excellent} ratings in Textual KIS (TKIS), Question Answering (QA), and Temporal Alignment (TRAKE).

\end{abstract}

\section{Introduction}
Interactive video event retrieval matters for archives that range from broadcasting to transportation and surveillance cameras and personal lifelogs~\cite{lokoc2021interactive,vo2025enhanced}. In competitive benchmarks such as the AI Challenge Ho Chi Minh City (AIC HCMC) and Video Browser Showdown (VBS), interactive frameworks~\cite{vinh2025conversational,le2025ucese,nguyen2025vortex} require operators to pinpoint specific event keyframes from hundreds of hours of raw video within strict time budgets.

In operational practice, two frictions cost the operator time or points. First, queries arrive piecemeal and must be shaped for the engine: Known-Item Search (KIS) hints are released over time, so the text in hand keeps growing, while the text towers of dual-encoders read at most 77~tokens~\cite{radford2021clip,zhang2024longclip}. Operators therefore compress hints by hand, and they also choose which modality to search (Sec.~\ref{sec:related}).

Second, broadcasts contain non-target regions such as station intros, commercial bumpers, and closing credits. Under the Distributed Retrieval Evaluation Server (DRES)~\cite{rossetto2021dres}, submitting a visually similar but non-ground-truth frame from these zones costs $-10$~points per attempt (Eq.~(\ref{eq:dres_full})), and visually identical scenes across episodes (e.g., recurring cooking shows or cycling stages) cause false positives without macro-level narrative context. Shot-level result lists also flood the screen with near-identical frames (Sec.~\ref{sec:challenge}).

To minimize routine operator interventions by default while retaining flexibility for domain edge cases, we present \textbf{1STAR}, an operator-centric retrieval system. Our contributions are:
\begin{enumerate}\setlength{\itemsep}{1.5pt}\setlength{\topsep}{2pt}
    \item \textbf{Narrative Story structuring (main contribution)}: Gemini 3.8 Flash~\cite{gemini2026flash} transforms noisy Optical Character Recognition (OCR) and Automatic Speech Recognition (ASR) streams into typed Story units (\texttt{Intro}, \texttt{Main} news stories, \texttt{Bump}, \texttt{Outro}). This unified structure fulfills three operational roles: (i)~a synthesized, entity-dense text lane that avoids the rank dilution caused by raw OCR/ASR tickers (finding 26--30~more queries in the top~50 than naive text fusion, and 13--15~more than visual search alone), (ii)~story-level result deduplication that clusters redundant shots into coherent news segments, and (iii)~temporal submission guardrails that eliminate DRES bumper penalty traps across diverse broadcast genres where static cues fail.
    \item \textbf{A long-context embedding in place of encoder fusion}: one WeMM-Embedding-2B~\cite{wemm2025} index accepts untrimmed hints. On 200~team-written queries it reaches about $2.4\times$ the Mean Reciprocal Rank (MRR) of a three-encoder fusion fed hand-compressed queries ($1.5\times$ with the input cut at 77~tokens, a further $1.6\times$ from the full context), and a truncation control attributes the gain from added hints to the longer context.
\end{enumerate}

\section{Related Work}
\label{sec:related}

\paragraph{Encoder Fusion and the Operator's Burden.}
Competition systems often fuse several dual-encoders by Reciprocal Rank Fusion (RRF)~\cite{cormack2009reciprocal}: the AIC HCMC 2025 winner~\cite{vinh2025conversational} combines BEiT-3~\cite{wang2023beit3}, MetaCLIP~2~\cite{chuang2025metaclip2} and Perception Encoder~\cite{bolya2025perception}, and Vortex~\cite{nguyen2025vortex} pairs CLIP~\cite{radford2021clip} with SigLIP~2~\cite{tschannen2025siglip2}. Most leave the choice of modality to the operator: separate text, OCR, ASR and object fields~\cite{vinh2025conversational}, OCR filter commands~\cite{nguyen2025vortex} and per-modality toggles~\cite{le2025ucese}. Two try to relieve it: ConvAgent~\cite{vinh2025conversational} lets a language-model agent select the modalities and U-CESE~\cite{le2025ucese} merges them into one ranked list, whereas 1STAR has one visual lane and one Story lane at fixed weights. Query-side language models in AIC systems typically enrich or paraphrase the query~\cite{vo2025enhanced,luu2025dante} rather than shorten it. Longer text is read by Long-CLIP~\cite{zhang2024longclip}, which stretches CLIP's input, and by embedding models built on autoregressive decoders, such as Tencent WeMM~\cite{wemm2025} and Qwen3-VL-Embedding~\cite{li2026qwen3vlembedding}; we ask whether one such model can replace the fusion.

\paragraph{Structuring Video with Language Models.}
On the video side, language models caption shots recurrently from frames and subtitles~\cite{le2025ucese}, clean and summarize ASR segments~\cite{pham2025mervin}, and, outside retrieval competitions, split hour-long videos into titled chapters from speech and frame captions~\cite{ventura2025chapterllama}. MERVIN~\cite{pham2025mervin} is the closest retrieval system to our Story lane, but it summarizes fixed-length ASR segments, and whole videos, for search only; Chapter-Llama~\cite{ventura2025chapterllama} is the closest in method, but its chapters carry free-form titles for navigation, so an intro or bumper is title text rather than a type. Story differs in what it produces and what it is for: typed units (news stories, bumpers, intros, outros) from OCR and ASR together, which feed deduplication and the operator's safety checks as well as the search index.

\section{Challenge Overview \& Dataset Dynamics}
\label{sec:challenge}

\subsection{Competition Framework \& DRES Penalty Formulation}
The AI Challenge Ho Chi Minh City 2026 (AIC HCMC 2026) evaluates interactive retrieval systems under strict real-time constraints using DRES~\cite{rossetto2021dres}, conforming to the VBS standard~\cite{lokoc2021interactive} and prior challenge benchmarks~\cite{do2025aic,le2025ucese,vo2025enhanced}. The 87~qualified teams are ranked in Table~A (university teams) and Table~B (high-school teams, 27 including 1STAR), each with its own prizes; the finals ran in a morning (Session~1) and an afternoon (Session~2) session.\footnote{Telemetry logs recorded by the official DRES evaluation server and analyzed post-competition across all 87 qualified teams. All scores and ranks in this paper come from these pre-appeal logs, which contained five queries with a 0.0\% solve rate across all 87 teams due to server-side ground-truth anomalies, and are excluded here. Ranks and cohort statistics in this paper refer to the 27 Table~B teams.} Each task has a time budget~$T_{\text{task}}$: 240\,s for Visual Known-Item Search (VKIS), and 300\,s for Textual Known-Item Search (TKIS), Question Answering (QA), and Temporal Alignment tasks. Scoring incorporates a linear time-decay function $f_T(t_{\text{submit}}) = 1 - t_{\text{submit}} / T_{\text{task}}$, where $t_{\text{submit}} \in [0, T_{\text{task}}]$ denotes elapsed time. The official DRES scoring objective for a correct submission is formulated as:
\begin{equation}
\text{Score}_{\text{full}} = \max\left(0, P_{\text{base}} + (P_{\text{max}} - P_{\text{base}}) \times f_T(t_{\text{submit}}) - k \times P_{\text{penalty}}\right),
\label{eq:dres_full}
\end{equation}
where $P_{\text{max}} = 100$ and $P_{\text{base}} = 50$ denote the maximum and baseline points, $P_{\text{penalty}} = 10$ is the deduction applied to every incorrect submission, and $k \ge 0$ is the number of erroneous attempts preceding the first correct one. For multi-event queries (Temporal Retrieval and Alignment of Key Events, TRAKE), partial credit applies if at least 50\% to $<100\%$ of the keyframes are correct in the first valid sequence: $\text{Score}_{\text{partial}} = \max\left(0, \frac{1}{2}\left[P_{\text{base}} + (P_{\text{max}} - P_{\text{base}}) \times f_T(t_{\text{submit}})\right] - k \times P_{\text{penalty}}\right)$. Each incorrect submission thus costs 10~points, equivalent to 60\,s of search under $T_{\text{task}} = 300$\,s, and $k \ge 5$ erodes the 50-point baseline, so submission guardrails matter.

\paragraph{Multimodal Corpus Dynamics.}
The corpus aggregates 1,486~videos ($\approx 325.6$~hours, all 720p) with 382,813~shots and 1,230,256~keyframes. TransNetV2~\cite{soucek2020transnetv2} cuts the shots of every series except \texttt{N}, whose videos are segmented at a fixed 1\,s. Keyframes are sampled adaptively: 1~per shot below 1\,s, 3~for shots of 1--4\,s, and 1~per second beyond. As Table~\ref{tab:dataset_summary} shows, the data splits into \textbf{Batch~1} (broadcast television, series \texttt{L21}--\texttt{L30}, including the culinary show \textit{Mon Ngon Moi Ngay}, \texttt{L26}) and \textbf{Batch~2} (Closed-Circuit Television, CCTV; sports and news, series \texttt{M}, \texttt{N}, \texttt{S}). The traffic CCTV of Series~\texttt{N} has no narrative cuts, so each video forms a single Story unit; it has no speech (ASR) but On-Screen Display (OSD) telemetry OCR (intersection banners, live timestamps).

\begin{table}[t]
\caption{Comprehensive breakdown of the AIC HCMC 2026 multimodal corpus.}
\label{tab:dataset_summary}
\centering
\resizebox{\textwidth}{!}{%
\begin{tabular}{llrrrrrc}
\toprule
\textbf{Tranche} & \textbf{Series \& Content Category} & \textbf{Videos} & \textbf{Keyframes} & \textbf{Shots} & \textbf{Hours} & \textbf{Story units} & \textbf{Modality Profile} \\
\midrule
Batch~1 & \texttt{L21}--\texttt{L22}: Morning/Evening News & 60 & 75,293 & 18,296 & $\approx 19.1$ & 1,255 & Visual + OCR + ASR + Story \\
Batch~1 & \texttt{L23}--\texttt{L24}: Cycling \& Sports/Dance & 68 & 31,197 & 3,056 & $\approx 8.9$ & 204 & Visual + OCR + ASR + Story \\
Batch~1 & \texttt{L25}: National Exam Lecture Slides & 88 & 138,749 & 10,142 & $\approx 36.2$ & 657 & Visual + OCR + ASR + Story \\
Batch~1 & \texttt{L26}: Culinary Show (\textit{Mon Ngon}) & 498 & 169,283 & 49,321 & $\approx 43.8$ & 1,494 & Visual + OCR + ASR + Story \\
Batch~1 & \texttt{L27}--\texttt{L30}: Cultural Documentaries & 159 & 79,864 & 16,877 & $\approx 22.7$ & 477 & Visual + OCR + ASR + Story \\
\midrule
Batch~2 & Series~\texttt{N}: Urban Traffic Surveillance CCTV & 298 & 177,054 & 177,054 & $\approx 49.1$ & 298 & Visual + OSD Telemetry OCR \\
Batch~2 & Series~\texttt{S}: National Cycling Tournaments & 12 & 168,119 & 31,432 & $\approx 46.6$ & 456 & Visual + OCR + ASR + Story \\
Batch~2 & Series~\texttt{M}: Television Broadcast Bulletins & 303 & 390,697 & 76,635 & $\approx 99.2$ & 6,502 & Visual + OCR + ASR + Story \\
\midrule
\textbf{Total} & \textbf{Consolidated Competition Corpus} & \textbf{1,486} & \textbf{1,230,256} & \textbf{382,813} & \textbf{$\approx 325.6$} & \textbf{11,343} & \textbf{Heterogeneous Hybrid} \\
\bottomrule
\end{tabular}%
}
\vspace{-0.25cm}
\end{table}

\subsection{Query Typology \& Operational Bottlenecks}
Competition rounds evaluate four retrieval paradigms: TKIS, with progressive text hints over 300\,s; VKIS, a 20-second looped reference clip without text (240\,s) that operators, barred from uploading media, must verbalize; QA, which asks for an answer and its evidence segment; and Temporal Retrieval and Alignment of Key Events ($\mathcal{Q}_{\text{TRAKE}}$, TRAKE), which asks for $M=4$ keyframes $\langle f_1, \dots, f_M \rangle$ in chronological order, $\text{FrameIndex}(f_1) < \dots < \text{FrameIndex}(f_M)$.

Telemetry from AIC HCMC 2026 and our checks point to three bottlenecks:
\begin{itemize}\setlength{\itemsep}{2pt}\setlength{\topsep}{2pt}
    \item \textbf{Long Queries Overflow the Text Tower}: In Series~\texttt{N} traffic queries (e.g., \texttt{tkis-23}), prompts describe several events and micro-attributes in more than 100~tokens, while the text towers of dual-encoders read at most 77~tokens; on this query the Table~B median was $0.00$ and $88.9\%$ of the 27~Table~B teams scored zero, consistent with this limit.
    \item \textbf{The Boundary Trap in Broadcast Programming}: Bulletins insert ``next in the programme'' bumpers that replay the climax of a story before the story itself, so identical footage exists twice while DRES accepts only one occurrence and a submission from the wrong one costs $-10$~points (\texttt{qa-09}, discussed in Sec.~\ref{sec:results}). This necessitates macro narrative segmentation (\texttt{Intro}--\texttt{Main}--\texttt{Bump}--\texttt{Outro}) to safeguard~submissions.
    \item \textbf{Frame-Level OCR Fragmentation \& Deduplication Flaws}: Procedural queries such as \texttt{trake-04} (Series~\texttt{L26} culinary shows) pair temporal alignment with sparse text: titles appear in bumpers, ingredient lists on intro cards, and cooking steps carry no text, so in our own check Best Matching 25 (BM25) over raw OCR text ranks the target video only 32nd; $96.3\%$ of the 27~Table~B teams scored zero on this query. Candidate presentation faces a granularity dilemma too: shot-level deduplication floods the user interface (UI) with near-identical frames, whereas video-level deduplication collapses a 20-minute bulletin of $20.92 \pm 2.29$~Story units into one card, hiding all but one of them. This motivates narrative Story units and story-level deduplication.
\end{itemize}

\section{Proposed 1STAR System Architecture}
\label{sec:system}

\subsection{System Overview \& Multi-Pipeline Architecture}
The 1STAR system couples an offline indexing pipeline with an online retrieval engine (Fig.~\ref{fig:architecture}) that searches two lanes: a visual lane and a Story lane. Offline, videos are cut into shots by TransNetV2~\cite{soucek2020transnetv2}, and keyframes are embedded by WeMM-Embedding-2B~\cite{wemm2025} into a Facebook AI Similarity Search (FAISS) vector index~\cite{johnson2019billion}. Scene text, speech and objects are extracted alongside (Sec.~\ref{sec:wemm}). OCR and ASR are not searched directly: their normalized text is synthesized into Story units by Gemini 3.8 Flash~\cite{gemini2026flash} and indexed into Elasticsearch. Online, the two lanes are fused into one list passing through guardrails.

\definecolor{cOff}{HTML}{E6F2E3}\definecolor{cOffE}{HTML}{3F8A3A}
\definecolor{cTa}{HTML}{DCE9F7}\definecolor{cTaE}{HTML}{2F6DB5}
\definecolor{cTb}{HTML}{FBE5CF}\definecolor{cTbE}{HTML}{D9731A}
\definecolor{cGd}{HTML}{F9DADA}\definecolor{cGdE}{HTML}{B3261E}
\definecolor{cGy}{HTML}{EFEFEF}
\begin{figure}[b]
\centering
\begin{tikzpicture}[
    >={Stealth[length=3.2pt,width=2.6pt]}, x=1cm, y=1cm,
    font=\fontsize{7}{7.8}\selectfont,
    base/.style={draw=black!60, line width=0.35pt, rounded corners=1.4pt, align=center, inner sep=1.4pt, minimum height=0.56cm, anchor=west},
    mod/.style={base, fill=cOff, text width=3.15cm},
    sto/.style={base, fill=cGy, text width=1.75cm},
    tA/.style={base, fill=cTa, draw=cTaE},
    tG/.style={base, fill=cGy},
    gd/.style={base, fill=cGd, draw=cGdE, line width=0.6pt},
    chip/.style={circle, fill=black!75, text=white, font=\fontsize{7}{7}\selectfont\bfseries, inner sep=1.2pt, minimum size=0.36cm},
    arr/.style={->, line width=0.4pt, black!70},
    band/.style={font=\fontsize{7.5}{8}\selectfont\bfseries, anchor=west}
]
\node[chip] at (0.18,-0.2) {A};
\node[band] at (0.42,-0.2) {Offline indexing};
\node[base, fill=white, text width=0.9cm] (n_vid) at (2.55,-0.2) {Videos};
\node[base, fill=white, text width=2.05cm] (n_tn) at (3.75,-0.2) {TransNetV2 cuts (\texttt{N}: fixed 1\,s)};
\node[base, fill=white, text width=2.35cm] (n_kf) at (6.2,-0.2) {Keyframes (1.23\,M)};
\draw[arr] (n_vid.east) -- (n_tn.west);
\draw[arr] (n_tn.east) -- (n_kf.west);
\coordinate (busL) at (0.12,-0.75);
\draw[line width=0.4pt, black!70] (n_kf.south) |- (busL);
\def\ra{-1.34}\def\rb{-2.3}\def\rc{-3.26}
\node[mod] (m1) at (0.57,\ra) {\textbf{WeMM-Embedding-2B}\\1024$\times$576 or 576$\times$1024\\512~tokens $\to$ 2048-D};
\node[sto] (s1) at (4.04,\ra) {\textbf{FAISS SQ8}\\2.52\,GB};
\node[mod] (m3) at (0.57,\rb) {\textbf{Co-DETR Swin-L}\\900~queries, small objects};
\node[sto] (s3) at (4.04,\rb) {\textbf{Class counts}\\per keyframe};
\node[mod] (m4) at (6.8,\ra) {\textbf{PP-OCRv6 + PARSeq-VN}\\+ BARTpho VEC};
\node[mod] (m5) at (6.8,\rb) {\textbf{Gemini 3.8 Flash}\\Intro/Main/Bump/Outro units};
\node[sto] (s5) at (10.27,\rb) {\textbf{Elasticsearch}\\BM25, Story};
\node[mod] (m6) at (6.8,\rc) {\textbf{Chunkformer-CTC}\\+ BARTpho VEC + ITN};
\foreach \i in {1,3,5}{\draw[arr] (m\i.east) -- (s\i.west);}
\draw[arr, line width=0.6pt, >={Stealth[length=4.2pt,width=3.6pt]}] (m4.south) -- (m5.north);
\draw[arr, line width=0.6pt, >={Stealth[length=4.2pt,width=3.6pt]}] (m6.north) -- (m5.south);
\draw[line width=0.4pt, black!70] (busL) -- (0.12,\rb);
\draw[line width=0.4pt, black!70] (6.35,-0.75) -- (6.35,\rc);
\foreach \y in {\ra,\rb}{\draw[arr] (0.12,\y) -- (0.57,\y);}
\draw[arr] (6.35,\ra) -- (m4.west);
\draw[arr] (6.35,\rc) -- (m6.west);
\begin{scope}[yshift=-0.40cm]
\draw[dashed, black!35, line width=0.3pt] (0.05,-3.3) -- (12.15,-3.3);

\node[chip] at (0.18,-3.58) {B};
\node[band] at (0.42,-3.58) {Online retrieval (per query)};
\node[base, fill=white, text width=1.05cm] (q) at (0,-5.18) {\textbf{Operator query}\\(text, VN)};
\node[tG, text width=1.95cm, minimum height=0.92cm] (tr) at (1.65,-4.3) {\textbf{Gemini 3.8 Flash}\\EN translation};
\node[tA, text width=1.95cm, minimum height=0.92cm] (enc) at (3.96,-4.3) {\textbf{WeMM text encoder}\\query $\to$ 2048-D};
\node[tA, text width=1.7cm, minimum height=0.92cm] (srch) at (6.27,-4.3) {\textbf{FAISS flat SQ8}\\exact search};
\node[tG, text width=4.2cm] (bm) at (1.65,-5.18) {\textbf{Elasticsearch BM25} over Story\\(original VN query)};
\node[tG, text width=4.2cm] (po) at (1.65,-5.98) {\textbf{Object filter} (soft gate)};
\draw[arr] (q.east) -- ++(0.1,0) |- (tr.west);
\draw[arr] (q.east) -- ++(0.1,0) |- (bm.west);
\draw[arr] (q.east) -- ++(0.1,0) |- (po.west);
\draw[arr] (tr.east) -- (enc.west);
\draw[arr] (enc.east) -- (srch.west);
\node[base, fill=cGy, text width=1.6cm, minimum height=2.61cm, anchor=north west] (t3) at (8.33,-3.84) {};
\node[anchor=north, align=center, text width=1.6cm, yshift=-2pt] at (t3.north) {\textbf{RRF}, $k{=}60$\\0.5 vision\\+ 0.5 Story\\+ story dedup};
\node[base, dashed, fill=white, text width=1.45cm, minimum height=0.6cm, anchor=south] (t4) at ($(t3.south)+(0,0.08)$) {\textbf{TRAKE}\\$\pm$180\,s};
\draw[arr, draw=cTaE] (srch.east) -- (srch.east -| t3.west);
\draw[arr] (bm.east) -- (bm.east -| t3.west);
\draw[arr] (po.east) -- (po.east -| t3.west);
\node[tA, text width=1.72cm, minimum height=0.92cm] (u1) at (10.3,-4.3) {\textbf{One result list}\\story cards};
\node[gd, text width=1.72cm, inner ysep=2.5pt, anchor=north west] (gu) at ($(u1.south west)+(0,-0.19)$) {\textbf{Guardrails}\\``!'' badge, trap modal,\\order check};
\node[base, fill=gray!25, text width=1.72cm, minimum height=0.45cm, anchor=north west] (dres) at ($(gu.south west)+(0,-0.19)$) {\textbf{DRES v2} submission};
\draw[arr, draw=cTaE] (t3.east |- u1.west) -- (u1.west);
\draw[arr] (u1.south) -- (gu.north);
\draw[arr] (gu.south) -- (dres.north);
\end{scope}
\end{tikzpicture}
\caption{Overall architecture of the 1STAR system. (A)~Offline indexing: OCR and ASR are not searched but feed the Story generator. (B)~Online retrieval: the visual lane gets the English translation of the operator's query and BM25 searches Story with the original; the two rankings are fused by RRF, and guardrails precede DRES (Sec.~\ref{sec:guardrails}).}
\label{fig:architecture}
\end{figure}
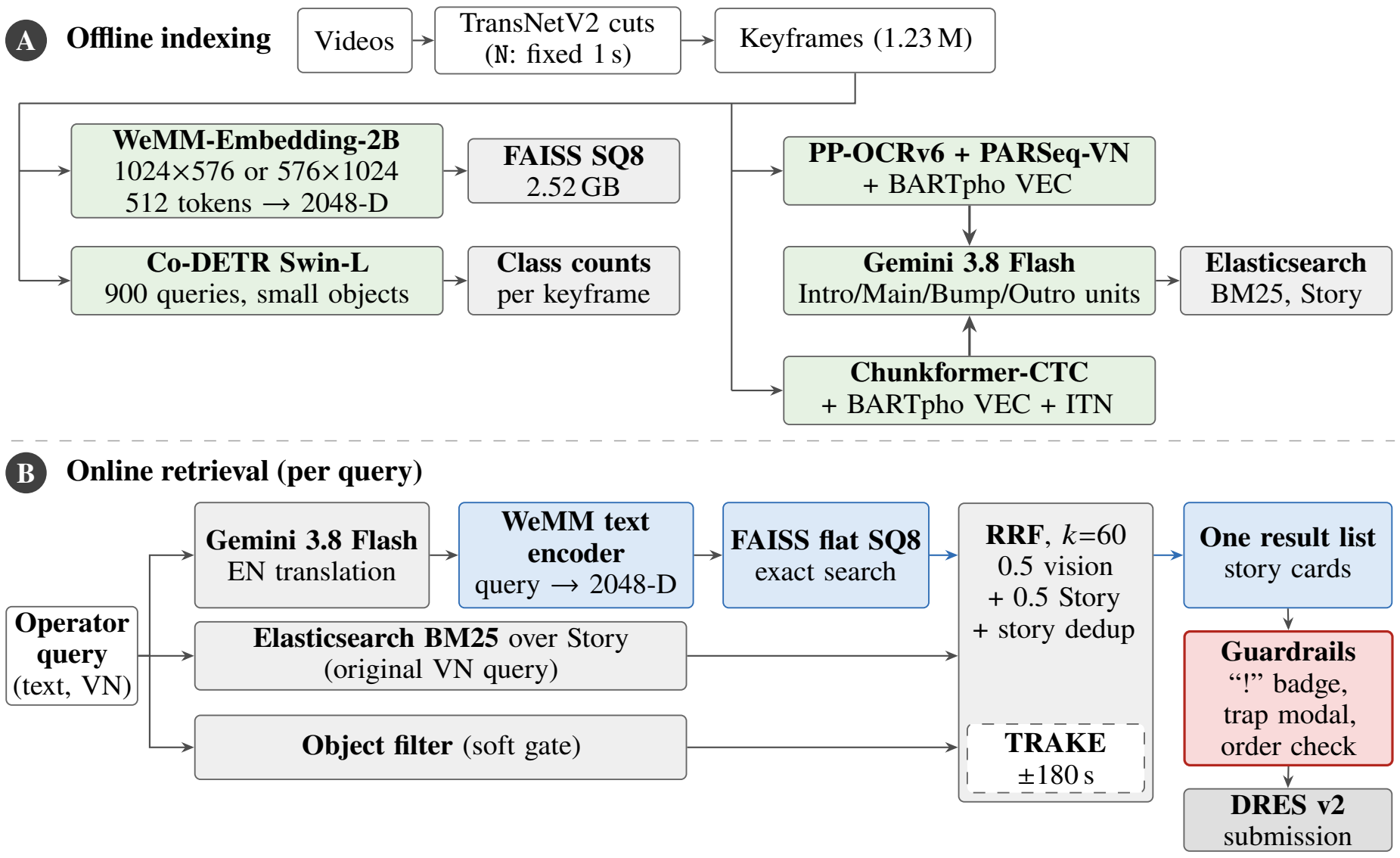
\enlargethispage*{5.0\baselineskip}
\subsection{Long-Context Visual Index \& Supporting Extraction Components}
\label{sec:wemm}
\paragraph{Long-Context Visual Index.}
Keyframes (720p, landscape or portrait) are resized, preserving aspect ratio, to 1024$\times$576 or 576$\times$1024, which yields 512~visual tokens. WeMM-Embedding-2B~\cite{wemm2025}, an autoregressive Vision-Language Model (VLM) with a Qwen3.5 backbone, pools the hidden state of the terminal \texttt{<embedding>} token under its official chat template into a 2048-D vector; FAISS SQ8~\cite{johnson2019billion} stores the 1.23M~keyframes in $\approx 2.52$\,GB for exhaustive search. By default the operator's Vietnamese query is translated to English by Gemini 3.8 Flash before it is encoded. Because the model accepts long text input, the operator pastes hints as they arrive instead of compressing them (Sec.~\ref{sec:experiments}).

\paragraph{Scene-Text, Speech and Object Extraction.}
Scene text is localized by PP-OCRv6~\cite{zhang2026ppocrv6}, transcribed by a Vietnamese PARSeq~\cite{bautista2022parseq}, and corrected by a BARTpho-based~\cite{tran2022bartpho} Vietnamese Error Correction (VEC) model that restores diacritics, word boundaries and typos. Speech is transcribed by Chunkformer-CTC (Connectionist Temporal Classification, CTC)~\cite{le2025chunkformer}, likewise corrected, and normalized by Inverse Text Normalization (ITN), which turns spoken numbers, plates and dates into alphanumeric form. Neither stream is searched directly: both feed the Story generator (Sec.~\ref{sec:story}). Objects are detected by Co-DETR with a Swin-Large backbone~\cite{zong2023detrs,liu2021swin}, stored as per-keyframe class counts, and applied as a soft-gated score mask $m(f) \in \{1.0, \epsilon\}$ ($\epsilon = 0.2$ if constraints are unmet).

\subsection{Narrative Story Structuring (Main Contribution)}
\label{sec:story}
\begin{figure}[t]
\centering
\includegraphics[width=\textwidth]{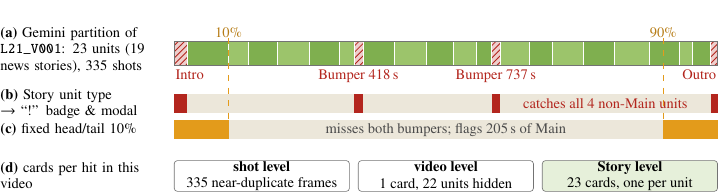}
\caption{Story structuring on a real bulletin (\texttt{L21\_V001}). (a)~Gemini 3.8 Flash splits it into 23~units: intro, 19~news stories (green), two bumpers and outro (red). (b)~Story unit types drive both ``!'' warning badges and the confirmation modal, catching all four non-Main units; (c)~a fixed head/tail 10\% baseline misses both bumpers (over 60~bulletins: 0~of 93~teaser bumpers, at 26--76\% of the programme; 16.5\% of Main Content falsely flagged). (d)~Cards per hit by dedup level.}
\label{fig:story}
\end{figure}

Broadcasts repeat one programme structure. To give every video an explicit structure, each video $\mathcal{V}$ is transcribed into timestamped, normalized OCR and ASR: $\mathcal{D}_{\mathcal{V}} = \{ (t_i, \text{text}_i^{\text{ocr}}, \text{speech}_i^{\text{asr}}) \}_{i=1}^M$. Gemini 3.8 Flash~\cite{gemini2026flash} (\texttt{thinking=low}) partitions the timeline into structural regimes: $\mathcal{V} = \mathcal{S}_{\text{intro}} \cup \mathcal{S}_{\text{main}} \cup \mathcal{S}_{\text{bump}} \cup \mathcal{S}_{\text{outro}}$, where $\mathcal{S}_{\text{bump}}$ holds the bumpers, i.e., ``next in the programme'' teasers in bulletins (93 in the 60~\texttt{L21}--\texttt{L22}~videos) and sponsor clips in the exam lectures (265 in the 88~\texttt{L25}~videos), and only $\mathcal{S}_{\text{main}}$ is penalty-free (Fig.~\ref{fig:story}). Each unit receives a title and an entity-dense summary written by the model (a recipe document for the culinary show); BM25 in Elasticsearch searches only the \texttt{title} and \texttt{description} fields, never the raw OCR or ASR text. The generator yields 11,343~Story units over the corpus (Table~\ref{tab:dataset_summary}). One Story artifact serves three roles. \textbf{Search:} the BM25~\cite{robertson2009probabilistic} ranking over Story text is the system's only text lane (Sec.~\ref{sec:rrf}), so the operator never chooses between OCR and ASR. \textbf{Deduplication:} candidates are deduplicated at story level via~$f^* = \arg\max_{f \in \mathcal{S}} S(f)$, so a bulletin shows one card per story instead of one per shot or one per video. \textbf{Safety:} the unit type drives both the ``!'' warning badges and confirmation modal of Sec.~\ref{sec:guardrails}, catching bumpers that a duration baseline misses (Table~\ref{tab:boundary}).

\subsection{Reciprocal Rank Fusion of Two Lanes \& TRAKE}
\label{sec:rrf}
The visual lane (WeMM, ordinal rank~$r_{\text{vis}}$) and the Story lane (BM25, rank~$r_{\text{story}}$) are fused by RRF~\cite{cormack2009reciprocal} without empirical score normalization: \mbox{$S(d) = \frac{0.5}{60 + r_{\text{vis}}(d)} + \frac{0.5}{60 + r_{\text{story}}(d)}$}, where ranks $r_{\text{vis}}, r_{\text{story}} \ge 1$ and smoothing constant~$k = 60$. For sequential queries $\mathcal{Q}_{\text{TRAKE}} = \langle e_1, \dots, e_N \rangle$ ($N \le 4$), candidate videos are scored by keyframe density $S_{\text{TRAKE}}(\mathcal{V}) = \frac{1}{N} \sum_{i=1}^N \max_{f \in \mathcal{K}_i \cap \mathcal{W}} S(f)$ within window~$\mathcal{W} = [\max(0, t_{\min} - 180\,\text{s}),\allowbreak t_{\max} + 180\,\text{s}]$, with chronological monotonicity $\text{FrameIndex}(f_1^*) < \dots < \text{FrameIndex}(f_N^*)$ verified interactively.

\subsection{Operator Interface \& Submission Guardrails}
\label{sec:guardrails}
\begin{figure}[t]
\centering
\includegraphics[width=0.80\textwidth]{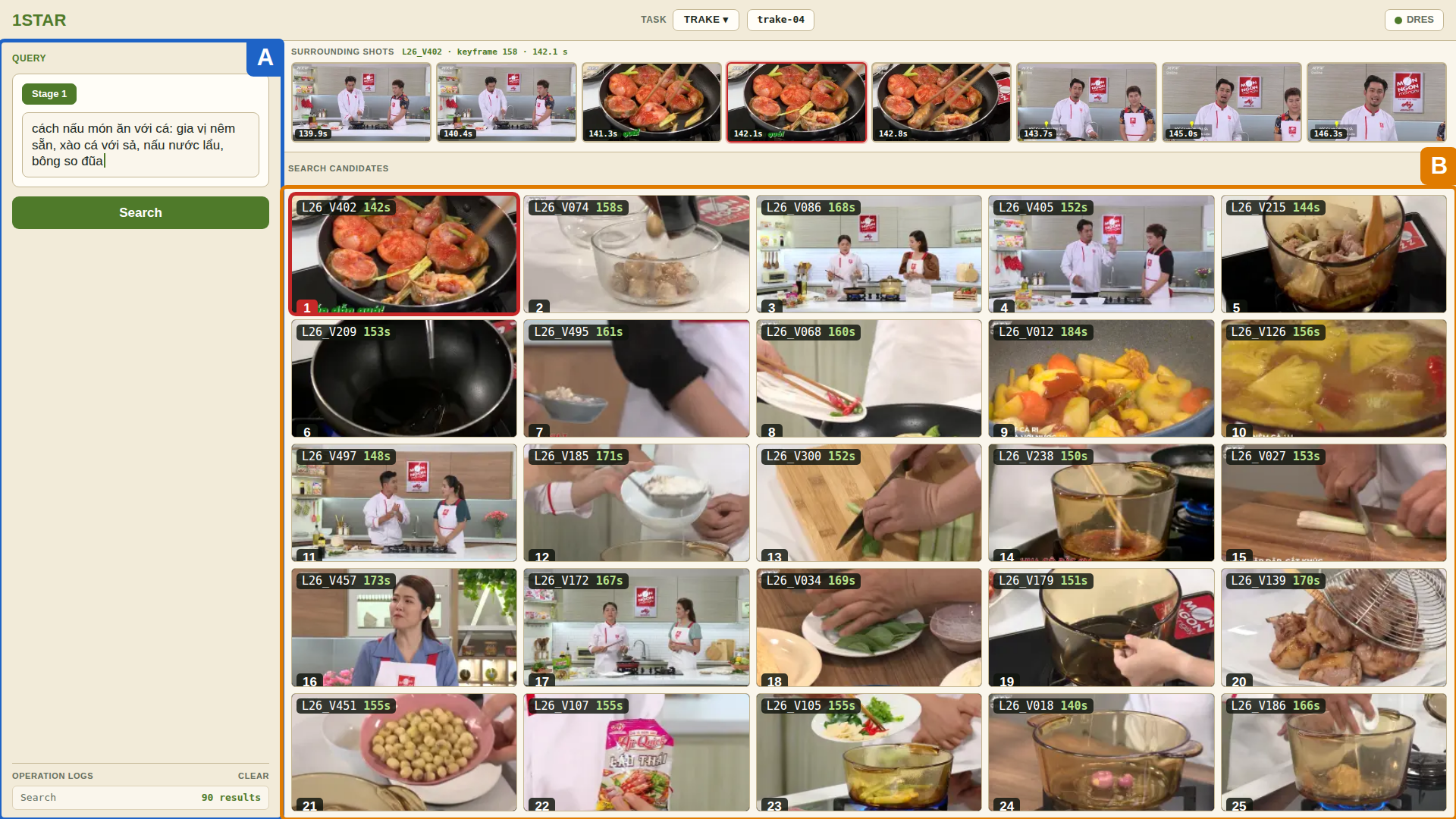}
\caption{Operator interface of 1STAR at competition resolution ($1920\times1080$) for the \texttt{trake-04} sequential narrative query. (A)~query panel; (B)~one ranked list of story cards with target \texttt{L26\_V402} at top-1; (C)~``!'' badges on frames in non-Main units ($\mathcal{S}_{\text{intro}} \cup \mathcal{S}_{\text{bump}} \cup \mathcal{S}_{\text{outro}}$).}
\label{fig:ui}
\end{figure}

The interface presents one ranked list of story cards (Fig.~\ref{fig:ui}) with no tabs; the visual and Story lanes are fused by default and the operator can switch a lane off. To safeguard operators against scoring deductions and baseline collapse ($k \ge 5$), three guardrails were active in the finals:
\begin{itemize}\setlength{\itemsep}{0pt}\setlength{\topsep}{1pt}\setlength{\parsep}{0pt}
    \item \textbf{Story-Type Visual Warning Badge (``!'')}: frames belonging to non-Main units ($\mathcal{S}_{\text{intro}} \cup \mathcal{S}_{\text{bump}} \cup \mathcal{S}_{\text{outro}}$) receive a red ``!'' badge on their candidate card (Fig.~\ref{fig:ui}(C)); on CCTV (Series~\texttt{N}), with no broadcast packaging, nothing is flagged. In contrast, a naive fixed head/tail 10\% baseline misses all 93~teaser bumpers (Fig.~\ref{fig:story}) and flags 16.5\% of valid Main Content (Table~\ref{tab:boundary}).
    \item \textbf{Anti-Boundary-Trap Confirmation Modal}: a submission inside $\mathcal{S}_{\text{intro}} \cup \mathcal{S}_{\text{bump}} \cup \mathcal{S}_{\text{outro}}$ opens a $-10$-point confirmation modal whose scrubber is tinted red for bumpers, intros and credits and green for Main Content (\textbf{Dual-Tone Scrubber Tinting}), under a \textbf{Zero Auto-Seeking Policy} that never moves the playhead (see Sec.~\ref{sec:results}).
    \item \textbf{TRAKE Monotonicity Assertion}: disables submission if the selected keyframes $\langle f_1, \dots, f_M \rangle$ break chronological order ($\exists i: \text{FrameIndex}(f_i) \ge \text{FrameIndex}(f_{i+1})$).
\end{itemize}

\section{Experimental Evaluation}
\label{sec:experiments}
\enlargethispage*{4.0\baselineskip}

\paragraph{Benchmark and Setup.}
We benchmark on the full corpus (Table~\ref{tab:dataset_summary}) with 200~known-item queries written by the authors after watching the target video. Each query has progressive hints in the style of the competition, and we report four input conditions: hint~1, hints~1--2 and hints~1--3 pasted verbatim, and a \emph{hand-compressed} query in which two team members, told to drop every function word and keep the important nouns, verbs and adjectives of hints~1--3, merged them into one text that fits the maximum text length of all three baseline encoders, so none of them truncates it. Queries are written in Vietnamese and translated to English by Gemini 3.8 Flash (\texttt{thinking=low}), the auto-translate path of the finals; the visual lane receives the English translation (used in all reported evaluations), whereas text lanes receive the original Vietnamese query. We measure Recall@$K$ and MRR against the annotated frame range; the operator inspects a top-50 grid, so R@50 is our headline recall. Configurations are compared with paired $t$-tests on the per-query reciprocal rank (200~queries, two-sided, Holm-adjusted over the twelve comparisons of WeMM with the fusion, Story with WeMM and Story with OCR+ASR in the four conditions) and, for R@50, with unpaired 95\% Newcombe intervals. All indexes use exhaustive FAISS search. The baseline is an RRF of Perception Encoder~\cite{bolya2025perception}, MetaCLIP~2~\cite{chuang2025metaclip2} and BEiT-3~\cite{wang2023beit3}, the configuration of the AIC HCMC 2025 winner~\cite{vinh2025conversational}. WeMM rows use the 2048-D index alone; WeMM-77 truncates query tokens such that the full template including the terminal \texttt{<embedding>} token fits within 77~tokens; \emph{+OCR+ASR} fuses WeMM with BM25 lanes over raw OCR and raw ASR text (weights 0.5/0.25/0.25) and \emph{+Story} with the BM25 lane over Story titles and summaries (0.5/0.5), both without object filters.

\begin{table}[t]
\caption{Known-item retrieval on 200~team-written queries (English translations) over 1.23M~keyframes: MRR / R@50 (\%). \emph{Compressed}: hints~1--3 merged by hand into one query that fits all three text towers. Significance tests are in the text.}
\label{tab:backbone}
\centering
\small
\setlength{\tabcolsep}{4.5pt}
\begin{tabular}{lcccc}
\toprule
\textbf{Configuration} & \textbf{Compressed} & \textbf{Hint~1} & \textbf{Hints~1--2} & \textbf{Hints~1--3} \\
\midrule
RRF of three dual-encoders & .187 / 58.0 & .129 / 42.5 & .134 / 44.0 & .134 / 44.5 \\
WeMM-77 & .304 / 63.5 & .260 / 57.5 & .279 / 57.5 & .280 / 57.5 \\
WeMM & .309 / 64.5 & .264 / 58.5 & .375 / 77.5 & .453 / 86.5 \\
WeMM + OCR + ASR & .261 / 59.0 & .217 / 51.0 & .323 / 69.0 & .395 / 79.0 \\
WeMM + Story & \textbf{.358} / \textbf{72.0} & \textbf{.311} / \textbf{65.0} & \textbf{.429} / \textbf{84.0} & \textbf{.516} / \textbf{94.0} \\
\bottomrule
\end{tabular}
\end{table}

\begin{figure}[t]
\centering
\includegraphics[width=0.70\textwidth]{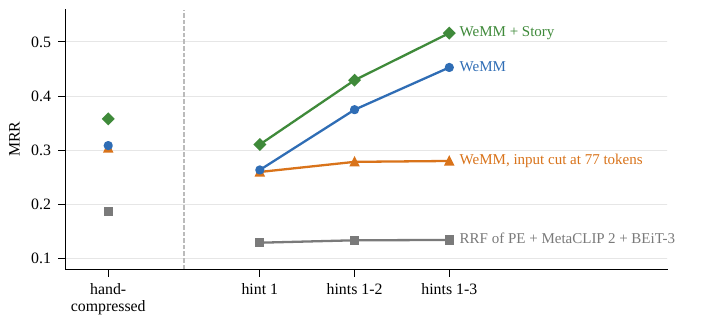}
\caption{MRR as hints accumulate (English queries); the hand-compressed query is shown at the left.}
\label{fig:hints}
\end{figure}

\paragraph{A Long-Context Embedding Replaces Encoder Fusion.}
The three-encoder fusion barely benefits from extra hints (MRR 0.129, 0.134, 0.134), whereas WeMM rises from 0.264 to 0.453 and R@50 from 58.5\% to 86.5\%, so the gap grows from $2.0\times$ to $3.4\times$ in MRR (Table~\ref{tab:backbone}, Fig.~\ref{fig:hints}). Cutting WeMM's input at 77~tokens removes the growth (MRR 0.260, 0.279, 0.280; R@50 fixed at 57.5\%), so the context effect reaches $\times 1.62$ at hints~1--3. The truncated model still scores about $2.1\times$ the fusion, so the remaining gap reflects a stronger backbone (model size, resolution and training data are not separated here). Hand compression is what the encoders force on an operator, and it cuts both ways: it helps the fusion (0.134 to 0.187~MRR) but hurts WeMM (0.453 to 0.309, R@50 86.5\% to 64.5\%). Even though the compressed query was written with full knowledge of the video and fits all three text towers, the fusion reaches 0.187~MRR and 58.0\% R@50, against 0.453 and 86.5\% for WeMM given the hints verbatim ($2.4\times$ MRR, $+28.5$~points R@50). On compressed input, where nothing is truncated, WeMM-77 and WeMM nearly coincide (0.304 and 0.309). On that compressed input the 6.5-point R@50 gap over the fusion is not distinguishable from zero (unpaired 95\% interval), but the paired tests find WeMM ahead of the fusion in every condition (Holm-adjusted $p < 0.001$) and ahead of WeMM-77 at hints~1--2 and~1--3 (unadjusted $p < 10^{-5}$), not at hint~1 or on the compressed query.

\paragraph{Story Lane versus OCR and ASR Lanes.}
\enlargethispage*{2.0\baselineskip}
With the Story lane the MRR is 0.311, 0.429 and 0.516 at hint~1, hints~1--2 and hints~1--3 (R@50 94.0\% at hints~1--3). It is above the OCR+ASR variant in all four conditions (by 0.094 to 0.121~MRR and 26 to 30~of the 200~queries at R@50) while using one lane instead of two; the unpaired 95\% interval of the R@50 difference excludes zero in every condition, and so does the paired MRR test (Holm-adjusted $p < 0.003$). It is also above WeMM alone (+0.047 to +0.064~MRR, 13 to 15~queries at R@50), significantly so at hints~1--2 and~1--3 (Holm-adjusted paired $p = 0.04$ and $0.008$) but not at hint~1 or on the compressed query. In contrast, fusing raw OCR and ASR falls below WeMM alone in every condition (by 0.047 to 0.058~MRR, 11 to 17~queries): crawling tickers and ASR transcription errors inject false lexical matches that dilute visual ranks. The Story lane circumvents this degradation via entity-dense narrative summaries; this compares Gemini-synthesized units with untuned raw text, without separating Large Language Model (LLM) enrichment from story-level indexing.

\paragraph{Bumper Boundaries and the Head/Tail Baseline.}
Table~\ref{tab:boundary} quantifies the failure modes of the naive head/tail 10\% baseline: while it catches the intro and outro of these bulletins, it misses all 93~teasers and erroneously flags 16.5--16.8\% of valid Main Content. To check the predicted boundaries, 100 bumpers were marked by hand on the video, each by one of two annotators and without sight of the model's output (25 from \texttt{L21}, 25 from \texttt{L22}, 50 from \texttt{L25}); a bumper counts as recovered when its start and end deviate from the hand-marked boundaries by at most~$\tau$ in total, with $\tau$ fixed before the model was run, and recall is 1.00 at $\tau = 3$\,s (95\% interval 0.96--1.00) and 0.88 at $\tau = 1$\,s (88 of 100, interval 0.80--0.94; 21/25, 21/25 and 46/50 by series). Precision is checked only weakly: on the 60~bulletins the on-screen ``Tiep theo'' cue marks 94~teasers and the model recovers~93, with no teaser unit lacking the cue, which the generator also reads. Across diverse broadcast genres---from news teasers to promotional interludes in educational lectures (\texttt{L25}, 265~sponsor bumpers)---Story structuring generalizes without genre-specific heuristics.

\begin{table}[t]
\caption{Failure modes of the naive head/tail 10\% baseline (without Story structuring) on programmes with bumpers. Baseline Caught: non-main units overlapping a 10\% boundary zone; Baseline Flagged: percentage of valid Main Content incorrectly marked by the naive rule.}
\label{tab:boundary}
\centering
\small
\setlength{\tabcolsep}{3pt}
\begin{tabular}{lrrrrr}
\toprule
\textbf{Series} & \textbf{Videos} & \textbf{Bumpers} & \textbf{Non-main} & \textbf{Baseline Caught} & \textbf{Baseline Flagged} \\
\midrule
\texttt{L21}--\texttt{L22} bulletins & 60 & 93 & 213 & 120 (56.3\%) & 16.5\% \\
\texttt{L25} lectures & 88 & 265 & 353 & 210 (59.5\%) & 16.8\% \\
\bottomrule
\end{tabular}
\end{table}

\paragraph{Limitations.}
Author-written queries may yield larger text gains than outside queries, though the five live queries of Sec.~\ref{sec:results} complement them. Baseline OCR/ASR weights were untuned, paired tests use reciprocal rank (R@50 has unpaired intervals), and the fusion baseline is evaluated as one unit. The hand check covers bumper recall only, not precision or news-story boundaries; deduplication (a bulletin of about 305~shots gives $20.92 \pm 2.29$~cards) shows compression, not correctness. Operators can override defaults (Story off on CCTV; five typed keywords on \texttt{trake-04}). We ran no user study or hint-compression baseline; effort is argued from design.

\section{Competition Results \& Qualitative Case Studies}
\label{sec:results}
\enlargethispage*{2.8\baselineskip}

\paragraph{Live Competition Telemetry \& Diagnostic Probes.}
In the official \textbf{AI Challenge Ho Chi Minh City 2026 (AIC HCMC 2026)} finals~\cite{AIChallenge2026}, 1STAR was evaluated across four interactive retrieval tracks on the 1,486-video corpus. The challenge organizers awarded 1STAR an overall performance evaluation rating of \textbf{Excellent}, with an \textbf{Outstanding} rating in Visual KIS alongside \textbf{Excellent} ratings in Textual KIS, QA, and TRAKE. In accordance with challenge publication guidelines, comparative cross-team leaderboards and competitive rankings are reserved for the official overview paper~\cite{AIChallenge2026}. Here, we present an operator-centric self-evaluation: Table~\ref{tab:case_study_stats} reports cohort diagnostic telemetry across four content domains. Rather than a comparative ranking, these five queries serve as diagnostic probes: \texttt{tkis-17} and \texttt{tkis-24} calibrate baseline difficulty across news and CCTV (44.4\% and 51.9\% zero rates), while the three case studies below examine acute operational bottlenecks and safety trade-offs under competitive pressure.

\begin{table}[t]
\caption{Diagnostic telemetry of the 27~Table~B cohort teams in AIC HCMC 2026 Finals~\cite{AIChallenge2026} across five queries in four content domains. Cohort Median and \textbf{Cohort Zero (\%)} (share of teams scoring 0.00) describe task difficulty under live DRES countdown. Track Rating reports the official aggregate evaluation awarded by the organizers to 1STAR for each query track. Active Modalities lists search lanes; guardrails (Sec.~\ref{sec:guardrails}) were active throughout. $^*$Verified algorithmic sequence; client socket exception during API dispatch prevented server registration. $^\dagger$Solved at first attempt ($k=0$); reflects boundary guardrail protection against false-positive teaser bumpers.}
\label{tab:case_study_stats}
\centering
\resizebox{\textwidth}{!}{%
\setlength{\tabcolsep}{8pt}
\begin{tabular}{lllrrcl}
\toprule
\textbf{Query ID} & \textbf{Track} & \textbf{Content Domain} & \textbf{Cohort Median} & \textbf{Cohort Zero (\%)} & \textbf{Track Rating} & \textbf{Active Modalities} \\
\midrule
\texttt{tkis-17} & TKIS & Broadcast News (\texttt{L21}) & 58.32 & 44.4\% & Excellent & WeMM + Story \\
\texttt{tkis-24} & TKIS & Traffic CCTV (\texttt{N}) & 0.00 & 51.9\% & Excellent & WeMM \\
\texttt{tkis-23} & TKIS & Traffic CCTV (\texttt{N}) & \textbf{0.00} & \textbf{88.9\%} & Excellent & WeMM \\
\texttt{qa-09} & QA & Science News (\texttt{M}) & 52.42 & 44.4\% & Excellent$^\dagger$ & WeMM + Story \\
\texttt{trake-04} & TRAKE & Culinary Show (\texttt{L26}) & \textbf{0.00} & \textbf{96.3\%} & Excellent$^*$ & WeMM + Story \\
\bottomrule
\end{tabular}%
}
\vspace{-0.05cm}
\end{table}

\subsection{Case Study 1: A Long Multi-Event Query on Silent CCTV}
Query \texttt{tkis-23} describes three sequential events (a worker dropping a bag, a woman retrieving it, an ambulance passing) in silent traffic footage (Series~\texttt{N}). Because CCTV footage lacks speech and forms single Story units, the Story lane was toggled off. In Table~B, \textbf{24~of~27~teams (88.9\%) scored zero} (median \textbf{0.00}; only 3~teams scored) under dual-encoder input limits. In contrast, 1STAR successfully localized the target event within the Excellent-rated TKIS track, with the visual lane ingesting the full description without truncation. This single query is consistent with, though not exhaustive proof of, the long-context retrieval advantage demonstrated in Table~\ref{tab:backbone}.

\enlargethispage*{6.5\baselineskip}
\vspace{-0.25cm}
\subsection{Case Study 2: Avoiding a DRES Penalty Hazard with Story-Based Guardrails}
\begin{figure}[t]
\centering
\includegraphics[width=0.68\textwidth]{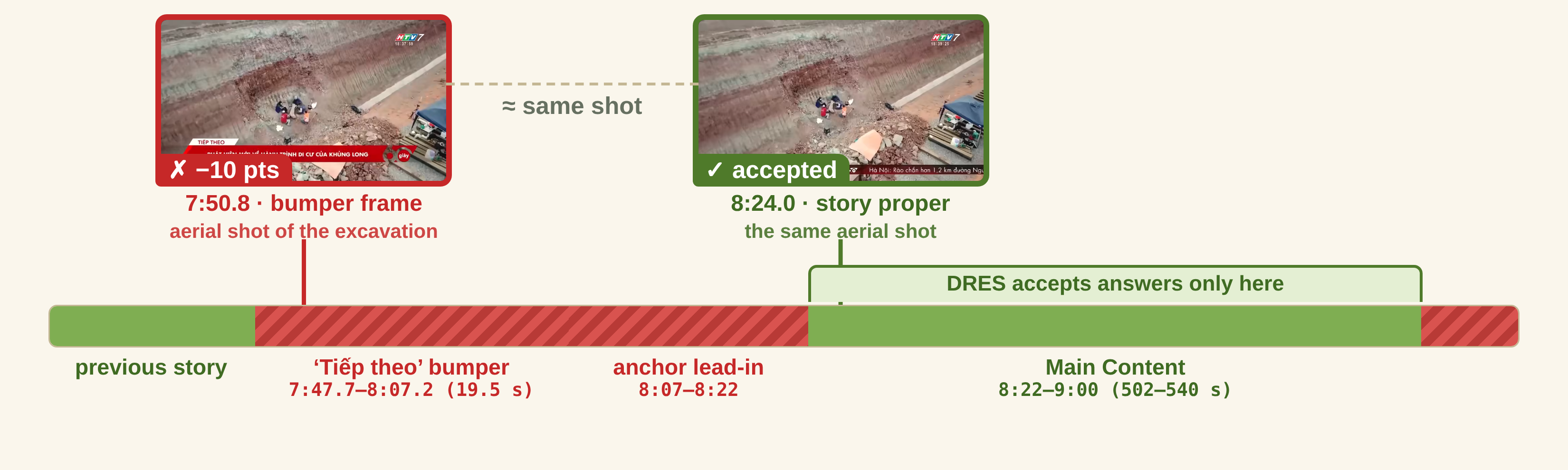}\\[1pt]
{\footnotesize (a)}\\[1pt]
\includegraphics[width=0.68\textwidth]{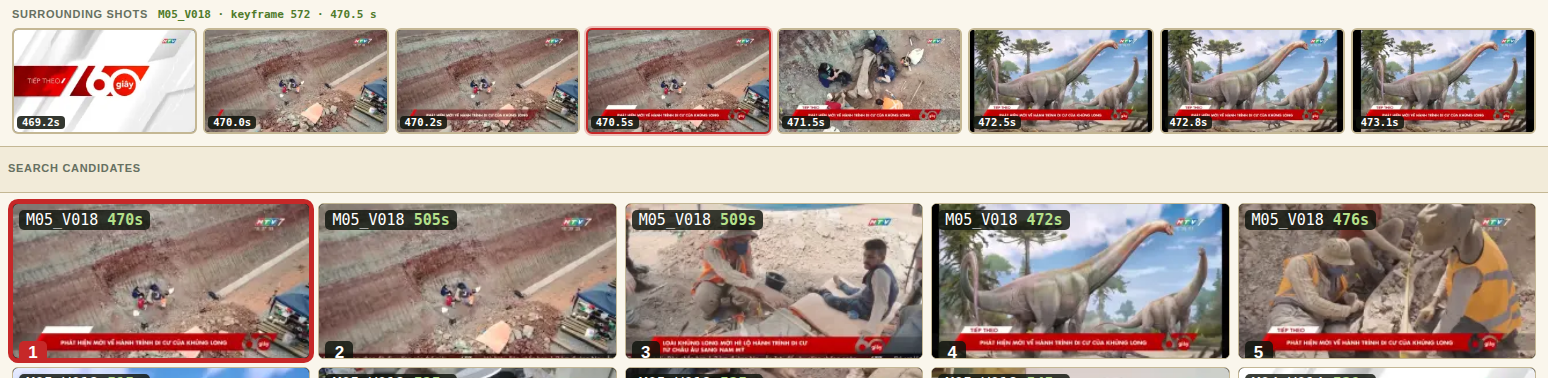}\\[1pt]
{\footnotesize (b)}\\[1pt]
\begin{minipage}[t]{0.44\textwidth}\centering
\includegraphics[width=\linewidth]{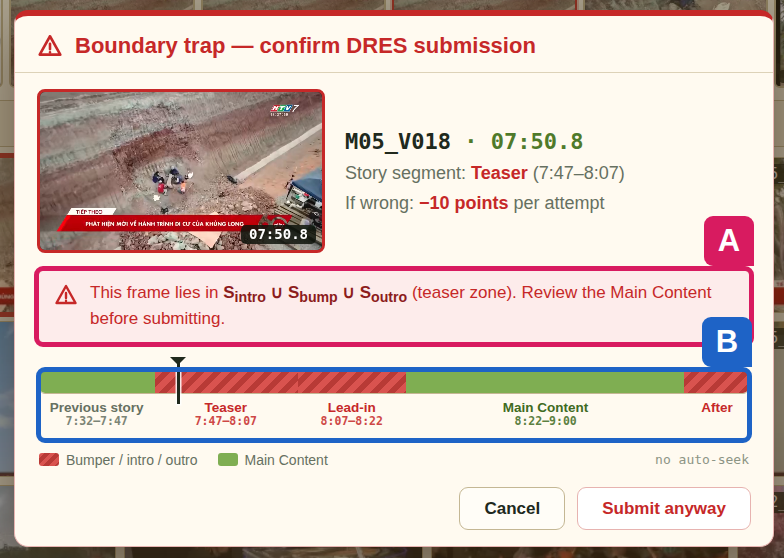}\\[1pt]{\footnotesize (c)}
\end{minipage}\hfill
\begin{minipage}[t]{0.41\textwidth}\centering
\includegraphics[width=\linewidth]{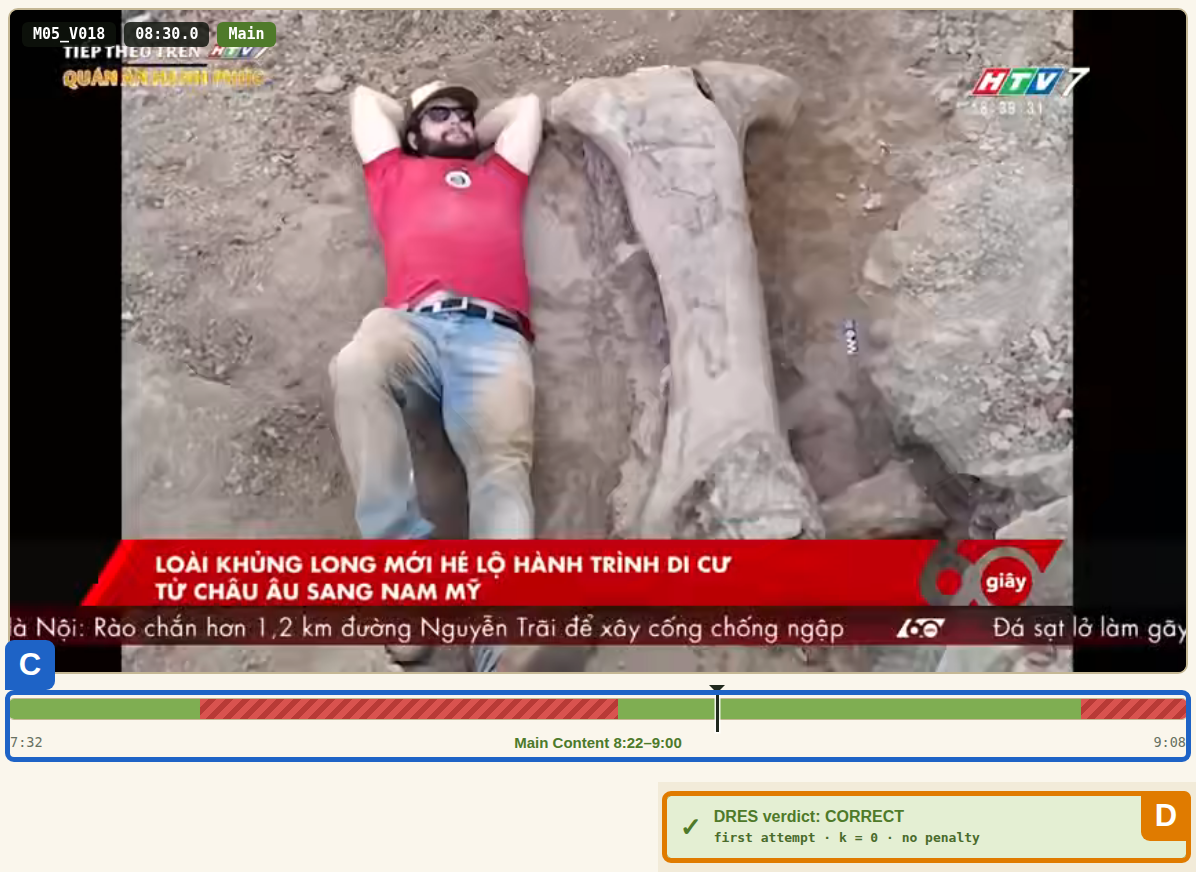}\\[1pt]{\footnotesize (d)}
\end{minipage}
\vspace{-0.2cm}
\caption{Case study \texttt{qa-09} (\texttt{M05\_V018}, $1920\times1080$). (a)~The same aerial shot lies in the ``Tiep theo'' bumper (7:50.8) and in the story (8:24.0); DRES accepts only 8:22--9:00. (b)~A result list with the bumper frame as its top candidate. (c)~Boundary-trap dialog on it: (A)~banner, (B)~dual-tone scrubber (red: bumper and lead-in; green: Main Content). (d)~Main Content frame (8:30) submitted at the first attempt: (C)~scrubber, (D)~DRES verdict.}
\label{fig:qa09}
\end{figure}

In Table~B, query \texttt{qa-09} was solved by 15~of the 27~teams (55.6\%), yet \textbf{only 1~of these 15~solving teams reached $\ge 90$~points}, reflecting widespread submission penalties across the cohort. The target video \texttt{M05\_V018} shows how a visually correct frame can be a false-positive trap (Fig.~\ref{fig:qa09}a): a 19.5\,s teaser bumper (``Tiep theo trong ban tin...'') previews the story with the identical aerial excavation shot that reappears at 504\,s, but organizers accepted answers only within 502--540\,s ($\approx 15$\,s after the bumper ends). Every submission from the bumper is therefore false and costs $-10$~points, which plausibly accounts for the flattened score distribution. In 1STAR the guardrail of Sec.~\ref{sec:guardrails} was active: a submission whose timestamp lies in $\mathcal{S}_{\text{intro}} \cup \mathcal{S}_{\text{bump}} \cup \mathcal{S}_{\text{outro}}$ opens the boundary-trap dialog (Fig.~\ref{fig:qa09}c), and the operator submitted a frame from \texttt{Main Content} at the first attempt ($k=0$, Fig.~\ref{fig:qa09}d) with zero penalty in the Excellent-rated QA track. The guardrail thus provides deterministic penalty avoidance through verified temporal bounds, protecting the operator from high-risk false alarms.

\vspace{-0.25cm}
\enlargethispage*{5.5\baselineskip}
\subsection{Case Study 3: Finding a TRAKE Target through the Story Lane}
\begin{figure}[!tb]
\centering
\includegraphics[width=0.44\textwidth]{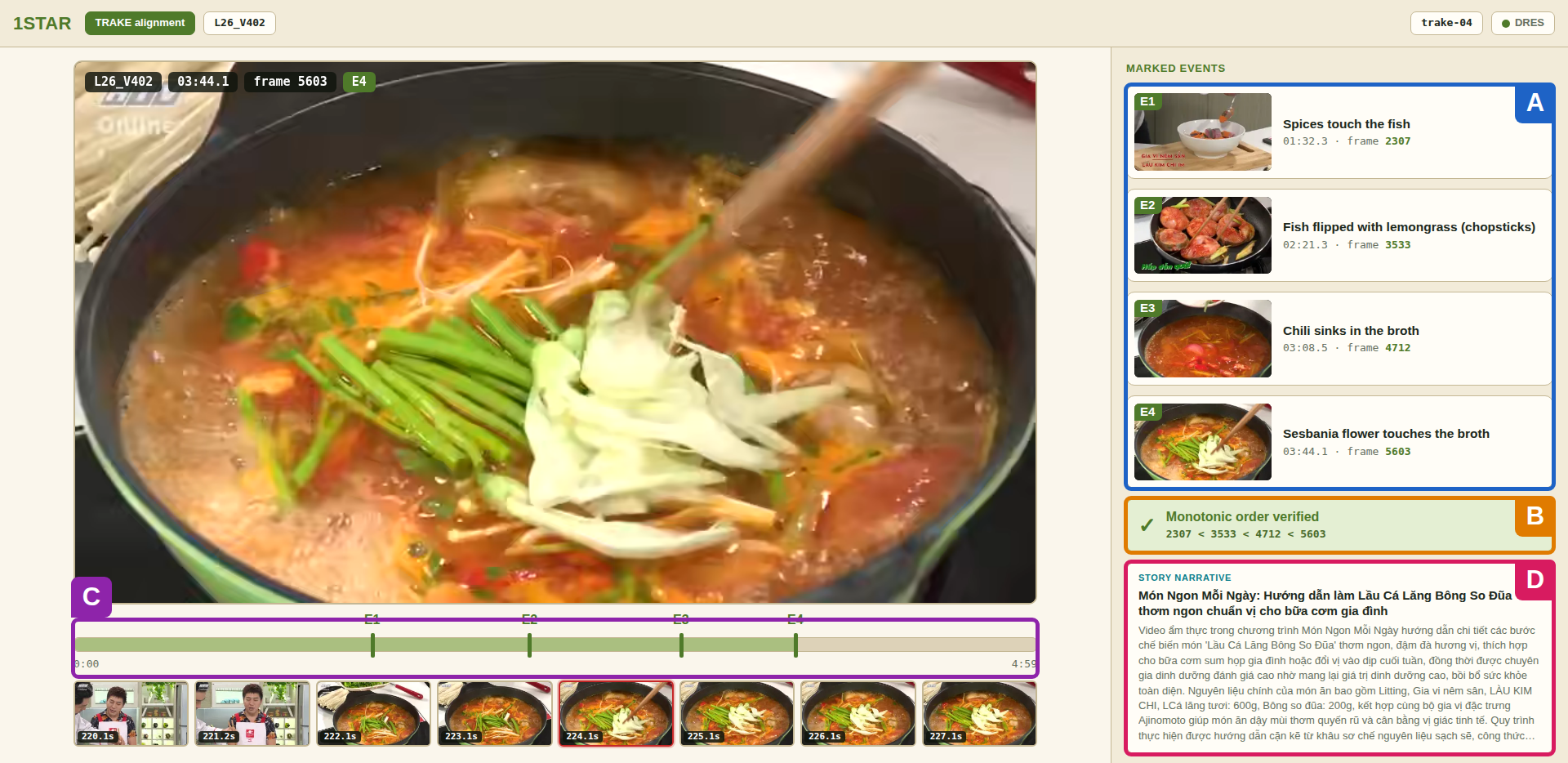}
\vspace{-0.25cm}
\caption{Case study \texttt{trake-04} (\texttt{L26\_V402}). After the Story query ranks the target first (Fig.~\ref{fig:ui}), the operator marks $E_1$--$E_4$ and the monotonicity assertion checks their order: (A)~events, (B)~order check, (C)~scrubber, (D)~Story card.}
\label{fig:trake}
\end{figure}

On the sequential query \texttt{trake-04} ($\mathcal{Q}_{\text{TRAKE}}$), \textbf{26/27~Table~B teams scored zero (96.3\% zero rate)}, with mean $1.01/100$, median \textbf{0.00}, and max $27.30$. The query specified four sequential events: spices touching fish ($E_1$), flipping fish with lemongrass ($E_2$), chili in broth ($E_3$), and sesbania flower touching broth ($E_4$), an alignment challenge~\cite{vu2025madtempo} compounded by DRES decay (Eq.~(\ref{eq:dres_full})). Homogeneous visual framing across 498~culinary episodes (\texttt{L26}) renders visual search ineffective. Under countdown pressure, the team used a parallel two-station strategy: Station~1 attempted rapid keyword extraction and visual browsing, which failed to isolate the episode, whereas Station~2 transcribed the multi-event narrative (cooking fish dish, lemongrass, chili broth, sesbania flower) into the Story lane. Leveraging recipe context synthesized by Gemini 3.8 Flash from OCR and ASR, BM25 ranked target video \texttt{L26\_V402} at Rank~1 (Figs.~\ref{fig:ui} and~\ref{fig:trake}); in contrast, searching raw OCR text ranks it 32nd. While the candidate keyframe sequence was verified algorithmically, an unhandled client socket exception during network dispatch prevented the final submission payload from registering on the server before the round ended. Despite this communication drop, the query validated the algorithmic efficacy of Story structuring in homogeneous archives, while highlighting the engineering necessity of resilient socket exception handling and automatic submission retries in competitive API environments.

\vspace{-0.40cm}
\section{Conclusion \& Future Work}
\label{sec:conclusion}
We presented 1STAR, an operator-centric retrieval system centered on narrative Story structuring: Gemini 3.8 Flash turns noisy OCR and ASR streams into typed Story units, deduplicating search results and powering temporal submission guardrails against DRES penalties. A single long-context WeMM-Embedding-2B index accepts untrimmed hints, outperforming hand-compressed three-encoder fusion by $\approx 2.4\times$ in MRR. In the official AI Challenge HCMC 2026 finals~\cite{AIChallenge2026}, 1STAR received an \textbf{Excellent} overall performance evaluation, rated \textbf{Outstanding} in Visual KIS and \textbf{Excellent} across Textual KIS, QA, and TRAKE tracks. Future work will conduct formal user interaction studies, incorporate automated socket retry mechanisms, and explore query-adaptive weighting between visual and Story lanes.

\pagebreak
\begin{credits}
\enlargethispage*{3.0\baselineskip}
\subsubsection{\ackname} Supported by HCMC DOST under AIC HCMC 2026. The authors thank the High School for the Gifted, VNU-HCM, for NVIDIA A100 GPU infrastructure.

\subsubsection{\discintname} The authors have no competing interests to declare that are relevant to the content of this article.
\end{credits}

\clearpage
\makeatletter
\renewenvironment{thebibliography}[1]
     {\section*{\refname}
      \enlargethispage*{4.5\baselineskip}
      \def\@biblabel##1{##1.}
      \fontsize{8.0pt}{9.6pt}\selectfont
      \list{\@biblabel{\@arabic\c@enumiv}}%
           {\settowidth\labelwidth{\@biblabel{#1}}%
            \leftmargin\labelwidth
            \advance\leftmargin\labelsep
            \usecounter{enumiv}%
            \let\p@enumiv\@empty
            \renewcommand\theenumiv{\@arabic\c@enumiv}%
            \setlength{\itemsep}{0pt}%
            \setlength{\parsep}{0pt}}%
      \sloppy\clubpenalty4000\widowpenalty4000%
      \sfcode`\.=\@m}
     {\def\@noitemerr
       {\@latex@warning{Empty `thebibliography' environment}}%
      \endlist}
\makeatother
\bibliographystyle{splncs04}
\bibliography{references}

\end{document}